\documentclass[12pt,letterpaper]{article}
\usepackage[margin=1in]{geometry}
\usepackage[T1]{fontenc}
\usepackage{lmodern,microtype,needspace,array}
\usepackage{amsmath,amssymb,amsthm,booktabs,enumitem,setspace}
\usepackage[round,authoryear]{natbib}
\usepackage[unicode,hidelinks]{hyperref}
\hypersetup{
  pdftitle={When Communication Design Substitutes for Information Design},
  pdfauthor={Keita Kuwahara},
  pdfsubject={Communication design and information design in finite Bayesian games},
  pdfkeywords={Communication design, information design, communication equilibrium, cheap talk, mediation}}
\setlist{leftmargin=1.7em,topsep=4pt,itemsep=3pt,parsep=1pt}
\newtheorem{theorem}{Theorem}
\newtheorem{proposition}{Proposition}
\newtheorem{corollary}{Corollary}
\newtheorem{lemma}{Lemma}[section]
\newcommand{\E}{\mathbb E}
\newcommand{\R}{\mathbb R}
\newcommand{\Cset}{\mathcal C}
\newcommand{\Oset}{\mathcal O}
\newcommand{\head}[1]{\par\Needspace{3\baselineskip}\medskip\noindent\textbf{#1}\enspace}

\title{When Communication Design\\
Substitutes for Information Design\thanks{%
This work was supported by JSPS KAKENHI Grant Number JP26KJ0921.}}
\author{Keita Kuwahara\thanks{Graduate School of Economics, The University
of Tokyo, 7-3-1 Hongo, Bunkyo-ku, Tokyo 113-0033, Japan.
\href{mailto:kuke0303@g.ecc.u-tokyo.ac.jp}{\nolinkurl{kuke0303@g.ecc.u-tokyo.ac.jp}}.}}
\date{\today}

\begin{document}
\begingroup
\renewcommand{\footnotesize}{\fontsize{9}{11}\selectfont}
\maketitle
\endgroup

\begin{abstract}
\noindent\looseness=-1
Under information design, the designer uses only players' reported types to determine what information each player receives. Under communication design, the designer sets the rules for cheap talk, including the number of rounds. In finite Bayesian games with at least three players, both designs yield the same set of equilibrium outcomes. Four rounds suffice for three players and two for four or more. With two players, however, certain outcomes of information design cannot be reproduced in any finite conversation, whatever the rules. Adding a third player to the conversation makes those outcomes attainable under suitable communication rules.

\medskip
\noindent\parbox[t]{\linewidth}{%
  \settowidth{\hangindent}{\textbf{Keywords.} }%
  \textbf{Keywords.} Communication~design, information~design,
  communication~equilibrium, cheap~talk, mediation.\par
  \textbf{JEL classification.} C72, D82, D83.}
\end{abstract}

\clearpage
\section{Introduction}

A designer can ask players what they know and privately recommend an action to each. How many rounds of cheap talk do the players need to achieve the same outcomes on their own?
In finite Bayesian games, four rounds suffice for three players and two for four or more. Both bounds are sharp. In some two-player games, no finite conversation suffices.

We compare two designs for the same game and the same objective. In both, players learn their types, communicate, and then act.
Under \emph{information design}, the designer commits to a recommendation rule based solely on players' reported types. A trusted mediator collects the reports in private, applies the rule, and privately recommends an action to each player. This is \emph{information design with elicitation} when the designer has no independent information \citep[Sections~6.1 and~6.4.2]{bergemannMorris2019}.

Under \emph{communication design}, the designer sets the number of rounds of cheap talk (the~deadline), chooses the message spaces, and specifies who may send messages to whom in each round.\footnote{\citet[Section~3]{koesslerSkreta2026} use the term differently. In their \emph{communication design game}, a principal chooses a device that collects players' reports and sends each player a private message.} Players send messages directly, without a trusted mediator. A message can be an exact real number. Its audience can be any group of other players, all of whom receive the same message. Players choose what to send and can randomize privately. In each round, all players send before anyone receives, so a reply takes another round.

An \emph{outcome} is a joint distribution of types and actions. We ask which outcomes can arise in Bayesian Nash equilibrium under each design. Under information design, it suffices to consider \emph{communication equilibria}, recommendation rules for which truthful reporting and obedience form a Bayesian Nash equilibrium \citep{myerson1982,forges1986}.

A mediator can reproduce any equilibrium outcome of cheap talk by simulating the players' strategies given their reported types and recommending the resulting actions. We show that with at least three players the two designs yield the same set of equilibrium outcomes. Four or more players can reproduce every communication equilibrium outcome in two rounds (Section~\ref{sec:extra}). Three players can do so in four rounds (Section~\ref{sec:threeconstruction}).

This equivalence holds for arbitrary payoffs and priors, even without full support. To our knowledge, it is new for three-player Bayesian games with private information, even when the number of rounds can depend on the game and the desired outcome.

\enlargethispage{4pt}
We allow the designer to select a favorable equilibrium. For any fixed deadline, restricting message spaces or audiences offers no advantage (Section~\ref{sec:four}).
Even if the players cannot reproduce a particular mediated outcome, another equilibrium might give the designer the same payoff. How much can the designer lose if the deadline is shortened by one round? In the following example, achieving the designer's objective can go from certain to impossible.

Consider a user who needs to answer one of two yes-or-no questions. A database provider knows both answers, but only the user knows which question is relevant. The provider wants to find out which one, and the user wants to keep it private. The designer succeeds exactly when the user answers the relevant question correctly and leaves the other unanswered. If the provider sends both answers, however, the user earns more by answering both questions (\emph{misuse}) than by answering just the relevant one (the \emph{intended use}).

Under information design, the user tells the mediator which question is relevant, and the provider reports both answers. The mediator gives the user only the relevant answer without revealing the question to the provider. The user then prefers the intended use, and the designer succeeds with probability one in equilibrium (Section~\ref{sec:retrieval}).

Under communication design, no finite conversation between the user and the provider alone gives the designer a positive probability of success in equilibrium. Now add a rival who has no private information and benefits if the user answers the relevant question incorrectly. With one rival, four rounds suffice to match the mediator's success probability of one. With two or more rivals, two rounds suffice. In either case, one fewer round reduces the maximum probability of success from one to zero (Proposition~\ref{prop:cost}).

Here the designer needs a third player but need not trust that player. More generally, let a third player with no final decision join a two-player game. The third player's type may be arbitrarily correlated with the other two types. For each mediated equilibrium outcome of the original game, the three players have strategies that reproduce it in four rounds. These strategies form an equilibrium whatever the third player's payoffs (Corollary~\ref{cor:interests}). No deviation by that player changes the joint distribution of all three types and the two actions. Before the original players act, the third player learns nothing further about their types or actions.

We apply Corollary~\ref{cor:interests} to a model of conflict based on \citet{hornerEtAl2015} and \citet{casellaEtAl2026}. Two countries must agree on how to divide a resource or face conflict. Each country's military strength is private information. A neighbor with no private information can help the two countries match the highest probability of peace a mediator can achieve, even if the neighbor prefers conflict. Four rounds suffice, and the neighbor learns nothing about either country's strength.

Now suppose the neighbor shares the designer's goal of maximizing the probability of peace. Each country privately sends the neighbor one of three messages, revealing the sender's strength. The neighbor then broadcasts one of five possible replies. With this simple two-round exchange, the countries can attain the same probability of peace as under optimal information design (Proposition~\ref{prop:peace}). No trusted mediator is needed, and the neighbor need not commit in advance to a response rule.

\Needspace{6\baselineskip}
\subsection{Related literature}

\head{Replacing a mediator.}
Three players can attain every communication equilibrium payoff if they can correlate their strategies before learning their types \citep[Proposition~1]{forges1990}. Generating this correlation by cheap talk raises incentive problems \citep{barany1992,benPorath1998}. Forges's cheap-talk protocol requires at least four players and starts before types are known. With a correlation device and no fixed deadline, even two players can implement communication equilibrium outcomes satisfying strict interim individual rationality \citep[Theorem~1]{vidaForges2013}.

Here three players generate the correlation after learning their types. They need neither punishment nor public verification of private messages. \citet{benPorath2003} and \citet[Corollary~2]{vida2005} assume rational recommendation probabilities. For each player, all types must strictly prefer the target communication equilibrium to some Bayesian Nash equilibrium of the underlying game. Ben-Porath assumes full support and uses one such equilibrium for all players. His corrected three-player protocol for sequential equilibrium permits public disclosure of private messages \citep{benPorath2021}. Vida allows a different equilibrium for each player and lets senders secretly copy private messages to the third player.

Four players suffice without punishment in normal-form games \citep[Theorem~4]{adgh2006}. For Bayesian games, \citet[Theorem~1]{adh2008} obtain the same result with a deadline that depends on the complexity of the mediator's rule. With three players, they use punishment and bound only the expected number of rounds. A fixed deadline is more demanding. In their three-player example, no fixed deadline suffices with countable message spaces (Theorem~2). Our four-round bound uses infinite precision.

\Needspace{7\baselineskip}
With public information and at least three players, \citet[Definition~6 and Theorem~10]{hellerEtAl2012} show that cheap-talk $\varepsilon$-equilibrium payoffs can converge to any communication equilibrium payoff as $\varepsilon\to0$. With private information, \citet[Theorem~1]{gerardi2025} attains these payoffs after types are learned, assuming at least four players, rational parameters, and public verification of past messages.\footnote{\citet{gerardi2004} obtains the same sequential equilibrium outcomes with and without a mediator for at least five players, rational game parameters, and full support. For rational recommendation probabilities, \citet{geffnerHalpern2024} establish this equivalence when up to $k$ players can deviate jointly and more than $3k$ players communicate synchronously. \citet{azacisEtAl2025} obtain sequential implementation with four players and private communication for regular, rational communication equilibria.} Our bounds concern exact implementation of the joint distribution of types and actions in Bayesian Nash equilibrium.

\head{The role of a third player.}
\citet[Theorems~3.1 and~10.1]{gossner1998} characterizes secure protocols for generating private signals. A deviator cannot change the joint distribution of others' signals or learn more about them than the deviator's own prescribed signal reveals. Related guarantees underlie the four-player constructions of \citet{geffnerHalpern2024} and \citet{azacisEtAl2025}. Corollary~\ref{cor:interests} shows that two players can implement any communication equilibrium outcome in four rounds with just one additional player. Both guarantees hold against deviations by this player, who has no final decision. Privacy is conditional on the player's type.

\citet{laclauEtAl2024} study a sender who observes the state and a receiver who chooses an action. Without a direct link, two disjoint paths suffice to reproduce all mediated outcomes in perfect Bayesian equilibrium, regardless of the intermediaries' preferences. In their construction, the sender reveals the state to two intermediaries, one on each path (p.~9). For games with several receivers, they ask how many disjoint paths are needed to transmit messages reliably without revealing them to intermediaries (p.~11).

For a single receiver linked directly to the sender, they conjecture that reproducing all mediated outcomes in perfect Bayesian equilibrium still requires at least two intermediaries (p.~10). In finite games, Corollary~\ref{cor:interests} gives a four-round implementation in Bayesian Nash equilibrium with one intermediary connected to both. The intermediary cannot change the joint distribution of the state and action or learn anything about either, even by deviating.

\head{Communication design.}
\citet[pp.~16--17]{jannSchottmueller2026} describe the choice of a discussion group as a form of communication design.\footnote{For related uses of the term, see \citet[Sections~4.1 and~5.1]{dessein2007} on message spaces and rounds of cheap talk in committees, \citet[p.~5 of the 2018 working paper]{migrow2021} on reporting hierarchies, and \citet{vanGilsEtAl2026} on microtargeting and sender transparency.} They show how group composition can encourage truthful communication. \citet{rivera2018} characterizes networks that preserve the outcomes available with direct access to a mediator. Here the designer need not restrict audiences, but the number of rounds matters. The two players in \citet{paesLemeEtAl2026} can commit to a conversation plan. Our players can deviate at any stage.

In his lecture on communication design, \citet[p.~39]{krishna2018} asks how many rounds of cheap talk are enough. In the model of \citet{crawfordSobel1982}, \citet{krishnaMorgan2004} show that moving from one round to two can benefit both parties. With a uniform prior and quadratic losses, two rounds attain the decision maker's optimal mediated payoff for small biases, while no finite number suffices for intermediate biases \citep[Theorem~3]{goltsmanEtAl2009}.\footnote{\citet{salamanca2021} characterizes the sender's optimal mediated payoff. If the sender cares only about the receiver's action, extra rounds cannot improve on the sender's best one-round payoff \citep[Supplement, Proposition~4]{lipnowskiRavid2020}. \citet{corraoDai2026} characterize when mediation helps such a sender.} Payoff comparisons can miss differences in outcomes. In \citet[Example~2 and Proposition~3]{agt2023}, full revelation maximizes both payoffs. Yet a mediator can induce a state--action pair that never occurs in any equilibrium of long cheap talk.

\Needspace{5\baselineskip}
\head{Computing recommendations.}
We draw on secure multiparty computation.\footnote{Consider four players, two rounds, and one potential deviator. With only one-to-one messages, some functions cannot be computed with statistical security \citep[Theorem~5]{ikkp2015}. Even with messages to pairs in round~1, finite bit strings cannot guarantee perfect security in general \citep[Theorem~1.1]{akp2020stat}. Our four-player construction uses both messages to pairs and infinite precision (Section~\ref{sec:extra}). Our three-player lower bound draws on the full versions of \citet[Sections~6--7]{akp2020stat} and \citet[Section~11]{akp2023}.} For three players, \citet[Theorem~1.5]{akp2023} give a four-round protocol that allows a small probability of error. Even a small error can give an indifferent player a strict incentive to deviate. Our implementations are exact. Conversely, a lower bound for secure computation need not rule out equilibrium implementation. In our database example, the mediator protects both sides' information, as in symmetrically private information retrieval \citep{gertnerEtAl2000}. Our lower bound imposes no privacy requirement.

Section~\ref{sec:model} defines the model. Sections~\ref{sec:four} and~\ref{sec:cost} establish the sharp round bounds. Section~\ref{sec:peace} applies the results to peace talks. Section~\ref{sec:scope} discusses message precision and sequential rationality. Section~\ref{sec:conclusion} concludes.

\section{Model}\label{sec:model}

Consider a finite Bayesian game $G$. Each player $i\in N=\{1,\ldots,n\}$ has finite nonempty sets of types $T_i$ and actions $A_i$. Write $T=\prod_i T_i$ and $A=\prod_i A_i$. Nature draws $t\in T$ from a common prior $\pi$. Types may be arbitrarily correlated, and $\pi$ need not have full support. Player $i$ observes only $t_i$. We write $t_{-i}$ and $a_{-i}$ for the other players' types and actions.

After observing their types, players communicate and then act simultaneously. Payoffs are $u_i:T\times A\to\R$ for player $i$ and $v:T\times A\to\R$ for the designer. Messages and delay have no direct payoff consequences.\footnote{If payoffs also depend on an unobserved state, take their conditional expectations given the type profile for each action profile.} In both problems the designer chooses a rule before types are drawn and cannot observe them directly. An \emph{outcome} is a joint distribution of types and actions. Implementation requires \emph{some} Bayesian Nash equilibrium to induce the specified outcome.

\subsection{Information design}\label{sec:mediator}

The designer commits to a recommendation rule $q:T\to\Delta(A)$, or \emph{direct communication device}. Here $\Delta(A)$ denotes the distributions on $A$. Players simultaneously report their types in private to a mediator trusted to follow $q$. Given reports $r\in T$, the mediator draws $a$ from $q(\cdot\mid r)$ and privately recommends $a_i$ to player $i$. The mediator has no independent information and cannot enforce actions.

Following \citet{vidaForges2013}, we call $q$ a \emph{communication equilibrium} if truthful reporting and obedience form a Bayesian Nash equilibrium. A player may both misreport their type and change their action as a function of the recommendation. Thus for every player $i$, every type $t_i$ of positive probability, every report $r_i\in T_i$, and every action rule $f_i:A_i\to A_i$, we require
\begin{equation}
 \sum_{t_{-i},a}\pi(t)q(a\mid t)u_i(t,a)
 \ \ge\ \sum_{t_{-i},a}\pi(t)q(a\mid r_i,t_{-i})
                 u_i\bigl(t,f_i(a_i),a_{-i}\bigr). \label{eq:IC}
\end{equation}
Randomized deviations are mixtures of these deviations. The probability on both sides is that of the \emph{true} type profile. A misreport can therefore make $q(\cdot\mid r_i,t_{-i})$ relevant even when $\pi(r_i,t_{-i})=0$.

Let $\Cset(G)$ denote the set of communication equilibria. Under truthful reporting and obedience, $q$ induces the outcome $\pi q$ defined by $(\pi q)(t,a)=\pi(t)q(a\mid t)$.\footnote{\citet[Section~6.4.2, p.~81]{bergemannMorris2019} identify communication equilibrium with information design with elicitation under \emph{join feasibility}. Elicitation means that players report their types. Join feasibility rules out conditioning recommendations on information beyond the type profile.}

\subsection{Communication design}\label{sec:talk}

Players talk directly to one another. The designer chooses a \emph{communication format} $P$ specifying a finite deadline of $|P|$ rounds, the permitted audiences, and the message spaces. The designer receives no reports and sends no recommendations. Write $G(P)$ for the resulting game.

\head{Timing and audiences.}
In each round all players send before anyone receives. An audience for $i$ is any nonempty set $S\subseteq N\setminus\{i\}$. The format specifies which pairs $(i,S)$ are available in that round and a message space for each such pair, or \emph{slot}. Player $i$ chooses one message per slot. Every member of $S$ observes the sender, the audience, and the same message, even if $i$ deviates. No one outside $S$ other than $i$ observes the message. A designated message may stand for silence. No player can compel subsequent disclosure or certification.

Audiences may overlap.\footnote{\citet{gerardi2004} allows messages to a subset of the other players. \citet[footnote~9]{blume2024} discusses addressing several such groups simultaneously.} For example, player 1 can send one message to $\{2,3\}$ and another to $\{3,4\}$ in the same round. Player 3 receives both. Player 1 can tell the two groups different things but cannot give players 2 and 3 different versions of the message to $\{2,3\}$.

A message to all other players is a \emph{broadcast}. The rules for opening slots and ending the conversation may depend on past broadcasts. The final actions do not count as a round.

\head{Messages and strategies.}
A message can be an exact real number. More generally, we allow any standard Borel message space, that is, a space measurably isomorphic to a Borel subset of the real line. This includes finite sets, countable sets, and the set of infinite bit strings. One real can encode a countable list of such messages to the same audience in a round. Throughout, we require Borel measurability and impose no computational restrictions.

Each player has a private seed consisting of independent fair bits. Seeds are mutually independent and independent of types. A strategy specifies messages and a final action as functions of the player's type, seed, and local history. This history records the schedule so far and all messages sent and received, including senders and audiences.

A deviation may change any part of the strategy, starting in the first round. In a Bayesian Nash equilibrium no unilateral deviation raises a player's expected payoff conditional on any type of positive probability. Let $\Oset(G,P)$ denote the set of equilibrium outcomes of $G(P)$.

\subsection{The designer's objective}\label{sec:values}

The designer maximizes expected payoff and can select a favorable equilibrium. Let $V_R$ be the value of communication design with at most $R$ rounds and $V_M$ the value of information design through a mediator.
\[
 V_R=\sup_{|P|\le R}\ \sup_{\nu\in\Oset(G,P)}\E_\nu[v(t,a)],
 \qquad
 V_M=\max_{q\in\Cset(G)}\E_{\pi q}[v(t,a)].
\]
The constraints~\eqref{eq:IC} make information design a finite linear program. A mixed equilibrium without communication supplies a feasible device by prescribing the corresponding mixed actions at the reported types.

Information design gives an upper bound. Fix an equilibrium of $G(P)$. At every reported type profile, including those outside the support of $\pi$, let the mediator simulate the equilibrium strategies and recommend the resulting actions. If~\eqref{eq:IC} failed, a player could profit in $G(P)$ by imitating the reported type and then changing their action. Thus
\[
 \Oset(G,P)\subseteq\{\pi q:q\in\Cset(G)\}
 \qquad\text{and hence}\qquad V_R\le V_M.
\]
The same revelation argument covers repeated exchanges with a mediator who has no independent information and cannot enforce actions. The direct device simulates the mediator along with the players.

\section{How many rounds suffice?}\label{sec:four}

At any deadline, the designer can leave all channels open. Let $P_R$ allow every player to send one real number to each audience in each of $R$ rounds. For every $R$,
\begin{equation*}
 \Oset(G,P_R)=\bigcup_{P:\,|P|\le R}\Oset(G,P).
\end{equation*}
Thus restricting message spaces or audiences cannot help a designer who can select a favorable equilibrium. This holds even when $V_R<V_M$.

To see why, take an equilibrium for any format $P$ with $|P|\le R$. In $P_R$, players encode the messages of $P$ as real numbers and decode invalid messages to a fixed default for each slot. They recover the schedule from the decoded broadcasts. In unused slots, including those after $P$ ends, they send constants and ignore incoming messages.

Any unilateral deviation in $P_R$ can be reproduced in $P$. The deviator retains the raw outgoing messages and sends their decoded values in active slots. By encoding incoming messages and inserting the known constants, the deviator reconstructs the history in $P_R$ and can simulate any remaining rounds before acting. Thus the extra slots create no profitable deviation. The reverse inclusion follows because $P_R$ itself is available.

Let $R_n$ be the least number of rounds needed to implement every communication equilibrium outcome in every $n$-player game $G$. Set $R_n=\infty$ if no finite bound exists.

\Needspace{10\baselineskip}
\begin{theorem}[Minimum number of rounds]\label{thm:four}
The sharp bounds are
\[
 R_2=\infty,\qquad R_3=4,\qquad R_n=2\quad(n\ge4).
\]
For every game $G$ with $n\ge3$,
\[
 \Oset(G,P_{R_n})=
 \bigcup_{P:\,|P|<\infty}\Oset(G,P)
 =\{\pi q:q\in\Cset(G)\}.
\]
In particular, $V_{R_n}=V_M$.
\end{theorem}

A particular game may require fewer rounds.\footnote{A single player can draw any obedient recommendation without communicating, so $R_1=0$.} For $n\ge3$, a single format matches the value of information design for every objective. Equilibrium selection matters because players could ignore all messages and play an equilibrium of the underlying game.

The main difficulty is to deliver each player's recommendation without creating new opportunities to deviate. In the database example, a user who learns the relevant answer might also learn enough about the other answer to prefer misuse. We first explain how four players solve this problem, then why our construction for three players takes two more rounds. Section~\ref{sec:incentives} shows that both constructions preserve incentives. Proposition~\ref{prop:cost} uses the same example to establish both sharpness and the two-player impossibility.

\subsection{Two rounds with four or more players}\label{sec:extra}

Return to the database example with two rivals. How can the provider supply just the answer the user needs without learning which question is relevant?

\head{Round 1.}
Write $1$ for yes and $0$ for no. Let $b=0$ if the first question is relevant and $b=1$ otherwise. The user draws two independent fair bits $x,y$ and sets $z$ so that
\[
 b=x+y+z\pmod 2.
\]
The user sends $x$ to both rivals, $y$ to the provider and the first rival, and $z$ to the provider and the second rival. Each pair receives its share in a single message. Each recipient sees two shares and learns nothing about $b$.

The provider will prepare a table with one row for each possible value of the missing share $x$. Before receiving any shares, the provider sends both rivals the same two independent random labels $K_0,K_1$, one per row. Each label is an infinite string of independent fair bits.

\head{Round 2.}
Knowing $y$ and $z$, the provider computes $b$ for each possible $x$ and looks up the answer. Row $x$ contains $K_x$ for a one and a fresh random label for a zero. The provider sends the table to the user. Simultaneously, each rival sends the user $K_x$ for the actual $x$.

The user reads a one if the entry in the selected row matches at least one returned label, and a zero otherwise. A fresh label matches with probability zero. The other row looks like an independent random string whichever bit it represents.

\head{Why use three tables?}
The provider could send an arbitrary table, so each rival also supplies one. In round 1 the provider splits each answer bit as the user splits $b$, sending one share to each pair among the other three players.

The first rival, for example, lacks $z$ and the two shares the provider sends to the user and the second rival, one per answer. For each of the eight possible combinations of these bits, the first rival can compute the answer and fill a row as above. The user knows which row applies. So do the provider and the second rival, who receive the same list of labels from the first rival in round 1 and return the label for that row in round 2.

The user takes the majority of the three answers. If one other player deviates, at least two tables follow the rule. For each, at least one player returns the correct label. The probability of guessing a fresh label drawn in the same round is zero. The majority therefore gives the correct answer for the reports encoded by the shares. As under mediation, the provider can misreport either or both answers.

Even if the user deviates, the shares they send specify one question. Both labels for each table refer to the same row. All other rows contain independent random labels, so the user learns only the requested answer. Appendix~\ref{app:short} extends this construction to arbitrary recommendations. For $n\ge4$, at least $n-2$ of the $n-1$ tables are reliable, a strict majority.

\subsection{Four rounds with three players}\label{sec:threeconstruction}

With three players, a message to both other players is public. Each recipient has only two senders, so there is no majority if they disagree.

One sender supplies a table of answers, shifting the rows at random and adding a fresh fair bit to each entry modulo two. This sender passes the shift and bits to the other sender, who supplies the row number and bit needed to read just the requested answer (Section~\ref{app:calculation}).

Either sender could distort the answer. To make replies verifiable, each player prepares a \emph{plan} before receiving any messages. The plan fixes a report, possibly false, and random inputs. From these the player computes a message for each of the others. Each reply bit depends on finitely many bits of the incoming messages. Its \emph{reply table} lists what to send for each combination. Thus each entry in the table of answers has its own reply table.

In round 1 each player privately sends a share of their plan and data for later checks to each of the others. The shares jointly fix the plan but reveal nothing individually.

In round 2 each pair publicly compares accounts of its shared data. Conflicting accounts trigger a \emph{dispute}. All players also contribute randomness for the checks.

Suppose all follow the strategy. In round 3 the players check each plan for consistency with one report and one set of random inputs. They publish the planned messages, each masked by a random string known to its recipient. The masked messages select one entry per reply table. In round 4 the players reveal these entries and read their recommendations.

\begin{table}[!htb]
\centering
\caption{How three players use the last two rounds}\label{tab:rounds}
\smallskip
\small
\renewcommand{\arraystretch}{1.15}
\begin{tabular}{@{}l >{\raggedright\arraybackslash}p{.32\linewidth} >{\raggedright\arraybackslash}p{.39\linewidth}@{}}
\toprule
Round 2 & Round 3 & Round 4\\
\midrule
No dispute & All checks pass. The masked messages select the replies. & The players reveal the replies and read their recommendations.\\
\addlinespace
No dispute & A failed check identifies the deviator. & The other two exchange types and use a table of recommendations.\\
\addlinespace
Dispute & The third player collects private reports. & The third player draws and delivers recommendations.\\
\bottomrule
\end{tabular}
\end{table}

If one player deviates, a failed check in round~3 identifies that player (Table~\ref{tab:rounds}). In round~4 the other two privately exchange types. At the same time, one sends the other a table of recommendations. For each possible pair of types, the sender draws an action profile from the mediator's rule $q$ using that pair and a fixed report for the deviator. Both players use the row for their actual types.

A dispute in round 2 identifies a pair that must include the lone deviator. The remaining player can therefore act as mediator in rounds 3 and 4. Neither case requires punishment.

\subsection{Why both constructions preserve incentives}\label{sec:incentives}

Fix any direct device $q$. If players follow instructions, both constructions generate $q(\cdot\mid t)$ at each type profile $t$ from bits sent in parallel (Appendix~\ref{app:sampling}). To analyze deviations, we use a standard simulation argument from secure multiparty computation \citep[see][Appendix~A.1]{akp2020stat}. Even if $q$ is not a communication equilibrium, a player facing the mediator can reproduce the effects of any unilateral deviation in the conversation.

Fix a deviating player $i$ of type $t_i$ and a strategy for $i$. Let $H_i$ contain everything $i$ knows just before acting, including $i$'s seed. Write $a_{-i}$ for the other players' actual actions. To simulate the deviation, player $i$ privately draws $\xi$ and reports $r_i(\xi)\in T_i$. Conditional on $\xi$ and the other types $t_{-i}$, the mediator draws $a^*$ from $q(\cdot\mid r_i(\xi),t_{-i})$. Player $i$ can simulate $H_i$ using only $\xi$ and the recommendation $a_i^*$.

Specifically, there is a measurable function $\psi_i$ such that, for every fixed $t_{-i}$,
\begin{equation}
 (H_i,a_{-i})\ \overset{d}{=}\ \bigl(\psi_i(\xi,a_i^*),a_{-i}^*\bigr).
 \label{eq:simulation}
\end{equation}
Here $\overset{d}{=}$ denotes equality in distribution. The law of $\xi$ and the functions $r_i,\psi_i$ may depend on $t_i$ and the deviation, but are the same for all $t_{-i}$. Player $i$ need not observe $\xi$ in the conversation.

The joint distribution matters because payoffs can depend on what others do. Facing the mediator, $i$ can take the action prescribed by the deviation at the simulated history. For each fixed $\xi$ this gives a single report and an action rule. If $q\in\Cset(G)$, inequality~\eqref{eq:IC} rules out a gain for each such pair and hence for their mixture.

Conversely, a player can imitate a report in the conversation by playing as that type and then changing their action. Thus unilateral deviations yield the same set of distributions of final actions in both settings, conditional on each $t_{-i}$.

The constructions use only $q$ and the type and action sets. Appendices~\ref{app:short} and~\ref{app:proof} verify the prescribed outcome and~\eqref{eq:simulation} for the two- and four-round conversations, respectively. This establishes the upper bounds in Theorem~\ref{thm:four}.

\looseness=-1 Why can the user and provider rely on a rival? We take participation as given. In our construction, the rival cannot affect the outcome and is indifferent among all available strategies.

\Needspace{15\baselineskip}
\begin{corollary}[Additional players with arbitrary preferences]\label{cor:interests}
Fix a communication equilibrium $q$ of a two-player game. Add one or more players with finite type sets and one action each, keeping the original pair's initial information and payoffs fixed. Let $\mu$ be any prior on the pair's types $t$ and the additional types $z$ with marginal $\pi$ on $t$. A single strategy profile implements $\mu(t,z)q(a\mid t)$ in Bayesian Nash equilibrium for all payoffs of the additional players. Four rounds suffice with one additional player and two rounds with two or more.

No unilateral deviation by an additional player $i$ changes this law. Given $i$'s type $z_i$, $H_i$ is independent of $(t,a)$. If $i$ has only one type, this independence is unconditional.
\end{corollary}

\begin{proof}
Extend $q$ by ignoring the additional players' reports and appending their only actions. Summing over $z$ in~\eqref{eq:IC} gives the original pair's constraints for every report and action rule. For the additional players, \eqref{eq:IC} binds for all payoffs, so the same strategies suffice.

Fix a deviation by an additional player $i$. In~\eqref{eq:simulation}, the rule ignores $r_i(\xi)$ and $a_i^*$ is fixed. At each $(t,z)$, the pair's simulated actions therefore follow $q(\cdot\mid t)$ independently of $\xi$. The law of $\psi_i(\xi,a_i^*)$ depends on the types only through $z_i$, proving both claims.
\end{proof}

\section{Rivals and the value of an additional round}\label{sec:cost}

How much can the designer lose if the deadline in Corollary~\ref{cor:interests} is shortened by one round? We return to the database example and vary only the number of rivals. For a binary objective $v$, call $v=1$ a success.

\Needspace{8\baselineskip}
\begin{proposition}[Rivals and rounds of cheap talk]\label{prop:cost}
For every $n\ge2$, there is an $n$-player game with independent types and a binary objective such that $V_M=1$ and
\[
\begin{array}{lll}
 V_R=0 & \text{for every finite }R & \text{if }n=2,\\[3pt]
 V_3=0 & \text{and}\quad V_4=1 & \text{if }n=3,\\[3pt]
 V_1=0 & \text{and}\quad V_2=1 & \text{if }n\ge4.
\end{array}
\]
\end{proposition}

If $V_R<V_M$, $R$ rounds cannot reproduce an optimal mediated outcome. Thus Proposition~\ref{prop:cost} gives all the lower bounds in Theorem~\ref{thm:four}, including $R_2=\infty$.

\subsection{Information retrieval and misuse}\label{sec:retrieval}

The user's task requires answering just one of two yes-or-no questions. The user (player~1) knows the index $J\in\{1,2\}$ of the relevant question. The provider (player~2) knows the database $X=(X_1,X_2)$, where $X_j$ is the answer to question~$j$. The index is uniform and the answers are fair bits. All three variables are independent. The remaining $n-2$ players are rivals. They have no private information and take no action after communication.

The provider and the user act simultaneously. The provider guesses $J$. Let $C$ indicate a correct guess. The user has two options.
\begin{itemize}
 \item \emph{Intended use.} The user answers only question~$J$ and earns $4/5$ if correct and zero otherwise. The designer succeeds exactly when the answer is correct.
 \item \emph{Misuse.} The user answers both questions and earns the fraction of correct answers. The provider bears an equal loss. The designer fails even if both answers are correct.
\end{itemize}
Let $B$ be the benefit from misuse, set to zero under the intended use. The user values privacy and the provider wants to identify the relevant question. Their payoffs are
\[
 u_1=1-C+\tfrac45 v+B,\qquad u_2=C-B.
\]
Each rival earns one if the user answers question~$J$ incorrectly and zero otherwise.

How can success be impossible when a blind guess is right half the time? In Table~\ref{tab:uses}, the user learns nothing about the database beyond the answers listed. For a given privacy payoff, the user prefers misuse with both answers or neither, but the intended use with only $X_J$.

\begin{table}[!htb]
\centering
\caption{The user's expected return apart from privacy}\label{tab:uses}
\smallskip
\small\renewcommand{\arraystretch}{1.12}
\begin{tabular}{@{}lcc@{}}
\toprule
Answers known to the user & Intended use & Misuse\\
\midrule
Neither answer & $2/5$ & $1/2$\\
Only the answer to question~$J$ & $4/5$ & $3/4$\\
Both answers & $4/5$ & $1$\\
\bottomrule
\end{tabular}
\end{table}

\head{Information design.}
Given reports $j$ and $x$, the mediator recommends the intended use with answer $x_j$ and always recommends the same index to the provider. A truthful user earns $4/5$ from the intended use and could earn only $(1+1/2)/2=3/4$ from misuse. Reporting the other index leaves misuse worth $3/4$ and reduces the expected return from the intended use to $2/5$. Neither report affects the provider's guess.

Whatever the provider reports, they learn nothing about $J$ and face no misuse. Thus truthful reporting and obedience form an equilibrium. This gives $V_M=1$ for any number of rivals, including zero. The constructions in Section~\ref{sec:four} attain the same value in four rounds with one rival and in two with more rivals.

\subsection{A common incentive argument}\label{sec:payoff}

To show that $V_R=0$, it suffices to consider $G(P_R)$ (Section~\ref{sec:four}). Take any finite $R$ with no rivals, $R=3$ with one rival, and $R=1$ with two or more.

In all three cases, we use deviations by the provider and the user to bound the user's equilibrium payoff from above and below. Fix an equilibrium. Let $s$ be the probability of success, $\tau$ the probability of a correct answer to question~$J$ under either use, and $p$ the probability that the provider guesses $J$ correctly. Thus $\tau-s$ is the probability of misuse with a correct answer to question~$J$.

\head{A fictitious database.}
Suppose the provider ignores $X$, draws an independent copy, and plays the equilibrium strategy for that copy, including the final guess. This preserves the joint distribution of $J$ and the players' actions. The provider still guesses correctly with probability $p$. The user's answers are now independent of the true database, so the provider loses $1/2$ on average whenever the user chooses misuse. Since the provider cannot gain, $p-\E B\ge p-\tfrac12\Pr(\text{misuse})$. Hence
\[
 \E B\le \tfrac12\Pr(\text{misuse})\le \tau-s.
\]
For the second inequality, if the user answered question~$J$ correctly less than half the time under misuse, replacing just that answer with a fair coin toss would pay. Thus
\begin{equation}
 \E u_1=1-p+\tfrac45s+\E B\le 1-p+\tau-\tfrac15s.
 \label{eq:upper}
\end{equation}

\head{A fictitious index.}
We will show that the user can ignore $J$, choose misuse, and achieve an expected fraction of correct answers of at least
\begin{equation}
 \tau-(p-\tfrac12).
 \label{eq:accuracy}
\end{equation}
The provider's guess is then independent of $J$. The privacy gain $p-1/2$ offsets the possible loss in accuracy. Comparing the deviation payoff with~\eqref{eq:upper} gives
\[
 1-p+\tau\ \le\ \E u_1\ \le\ 1-p+\tau-\tfrac15s,
\]
which forces $s=0$. It remains to establish~\eqref{eq:accuracy}.

\head{Two or more rivals and one round.}
By simultaneity, the incoming messages and $X$ are jointly independent of $J$ and the user's seed. The user can send constants and choose a most likely answer to each question based on the incoming messages. For each $j$ this is at least as accurate as the equilibrium answer given $J=j$. Averaging gives at least $\tau$. The provider can guess a fixed index without affecting $B$, so $p\ge1/2$. This proves~\eqref{eq:accuracy}.

\subsection{No rivals and any finite number of rounds}\label{sec:two}

Without a rival, the user and the provider both observe the entire transcript $H$. Write $\xi_i$ for player~$i$'s private seed. The pairs $(J,\xi_1)$ and $(X,\xi_2)$ start out independent and remain independent conditional on $H$. Given the transcript so far, each player's next message depends only on that player's own pair. Conditioning on the two messages therefore updates the two factors of the product distribution separately. Induction gives the claim, using regular conditional distributions for continuous messages.\footnote{For the related restriction to mixtures of Nash equilibrium payoffs under complete information, see \citet[Section~9(a)]{aumannHart2003}.}

Write $\lambda=\Pr(J=1\mid H)$. The provider can guess a most likely index given $H$ without affecting $B$. Consequently
\[
 \tfrac12+\E|\lambda-\tfrac12|
 =\E\max\{\lambda,1-\lambda\}\le p.
\]
For $j=1,2$, let $g_j$ be a most likely answer to question~$j$ given $H$, breaking ties in favor of zero. Write $a_j=\Pr(X_j=g_j\mid H)$. Given $H$, the pair $(J,\xi_1)$ provides no further information about $X$. The user's conditional accuracy on question~$j$ is therefore at most $a_j$ even when $J=j$. Hence
\begin{equation}
 \tau\le \E[\lambda a_1+(1-\lambda)a_2]
 \le \E\!\left[\frac{a_1+a_2}{2}\right]+p-\tfrac12.
 \label{eq:averaging}
\end{equation}
Indeed, the difference between the weighted and unweighted averages is $(\lambda-1/2)(a_1-a_2)$. Its absolute value is at most $|\lambda-1/2|$, which gives the second inequality.

Now let the user replace $J$ with an independent uniform draw and follow the equilibrium communication strategy for that index. This preserves the joint law of $(X,H)$ but makes the provider's guess independent of $J$. Answering both questions with $g_1,g_2$ gives expected accuracy $\E[(a_1+a_2)/2]$. By~\eqref{eq:averaging}, this proves~\eqref{eq:accuracy} and hence $s=0$ for every finite deadline.

\subsection{One rival and three rounds}\label{sec:one-rival}

With a rival, the user can receive replies that the provider does not observe. We first show how a deviation by the rival restores the conditional independence needed for~\eqref{eq:averaging}. We then show how the user alone can recreate the replies for a fictitious index.

\head{The rival's deviation.}
With three players, each message is private or a broadcast. The rival draws the prescribed first-round messages and then resamples only the private message to the user, conditional on the rival's broadcast \citep[as in][Section~11]{akp2023}. The user can simulate this draw without the rival's seed. The rival sends the new message but proceeds as if the original had been sent. The rival uses the actual broadcasts and replaces each private message from the user with a fixed dummy message. The rival cannot gain, so the user answers question~$J$ correctly with probability at least $\tau$.

\head{What the provider can infer.}
Let $D$ consist of the rival's and the provider's first broadcasts and the provider's first private message to the user. Let $H$ consist of $D$ together with the user's broadcasts and private messages to the provider in rounds 1 and 2. Both the provider and the user observe $H$.

The rival's deviation preserves the joint law of $(J,H)$. Given $D$, the rival's first private message to the user still has its equilibrium distribution. The user sends in round 2 before receiving any replies in that round. The user's round-3 messages could reflect the rival's changed behavior, but they arrive too late to influence a reply.

As in Section~\ref{sec:two}, write $\lambda=\Pr(J=1\mid H)$. The provider can use $H$ to guess a most likely index in equilibrium. Since the rival's deviation preserves the law of $(J,H)$, we still have $\E|\lambda-1/2|\le p-1/2$.

\head{What the user can infer.}
Under the rival's deviation, let $L$ collect the replies the user receives in rounds 2 and 3. Let $Y$ consist of $X$ and the original seeds of the rival and the provider. Let $Z$ consist of $J$, the user's seed, and the independent randomness used to resample the message to the user. We claim that $(X,L)$ and $Z$ are independent given $H$.

Initially $Y$ and $Z$ are independent. Conditioning on $D$ restricts only $Y$. Given $D$, the resampled message and the user's contributions to $H$ depend only on $Z$. Thus $Y$ and $Z$ remain independent given $H$. Now $L$ is determined by $H$ and $Y$. The rival ignores private messages from the user, and $H$ contains every other message the user sends through round 2. This proves the claim.

Define $g_j$ and $a_j$ as in Section~\ref{sec:two}, now conditioning on $(H,L)$ under the rival's deviation. Conditional independence implies that $\Pr(J=1\mid H,L)=\lambda$ and that knowing $Z$ cannot improve on $g_1,g_2$. The user's answer to question~$J$ depends only on $(H,L,Z)$. Its probability of being correct is therefore at most $\E[\lambda a_1+(1-\lambda)a_2]$ and, by the rival's incentive constraint, at least $\tau$. Thus~\eqref{eq:averaging} holds with expectations taken under the rival's deviation.

\head{The user's deviation.}
Now let the rival follow the equilibrium strategy. The user draws an independent uniform index and plays that type through round 2 with two changes. First, the user sends the rival the fixed dummy message in private, retaining the original messages for later calculations. Second, the user ignores the rival's first private message and resamples it conditional on the rival's first broadcast. The user sends constants in round 3 and then chooses misuse with answers $g_1,g_2$.

To compare the two deviations, use the fictitious index as the true index when the rival deviates. Hold the database, the original seeds, and the randomness used for resampling fixed. The user now sends the dummy message that the rival used in place of the user's private messages. The user acts on the same resampled message, and the provider receives the same messages through round 2. Thus $(X,H,L)$ is identical in the two cases. The user attains $\E[(a_1+a_2)/2]$ without using the true index. This proves~\eqref{eq:accuracy} and completes the proof of Proposition~\ref{prop:cost}. \hfill$\square$

\Needspace{20\baselineskip}
\section{Peace talks}\label{sec:peace}

Two countries negotiate over 100 units of a resource. A neighbor can join the talks but has no private information or final decision. By Corollary~\ref{cor:interests}, four rounds suffice to reproduce any mediated outcome, whatever the neighbor wants.

We use the conflict model of \citet{hornerEtAl2015} as adapted by \citet[Sections~2--3]{casellaEtAl2026}. Each country is independently strong or weak with equal probability and observes only its own type. After the talks the countries act simultaneously. Each demands 30, 50, or 70 units or withdraws. If neither withdraws and their demands sum to at most 100, there is peace. Each gets its demand and any remainder is lost. Otherwise there is conflict. Countries of the same type then get 35 each. If their types differ, the strong country gets 70 and the weak country gets zero.

The designer maximizes the probability of peace. Under the optimal rule of \citet[Section~3.1]{casellaEtAl2026}, two strong countries sometimes fight. Can a neighbor that wants peace do as well in two rounds without committing to a rule?

\begin{proposition}[Peace talks]\label{prop:peace}
The maximum probability of peace under information design is $V_M=7/8$. If the neighbor earns one for peace and zero for conflict, two rounds of cheap talk with finite message spaces attain this value.
\end{proposition}

\begin{proof}
Let $\delta$ denote the probability of conflict in a communication equilibrium. A strong country can guarantee $(35+70)/2=52.5$ by withdrawing. A weak country can report that it is strong and obey the recommendation. By independence, the opponent's type and both actions then have the same joint distribution as if the country were strong. The weak country earns as much as the strong type in peace and 35 less in conflict against either type. Since each country is strong with probability $1/2$, conflict conditional on a strong type has probability at most $2\delta$. Each weak type thus earns at least $52.5-70\delta$. The two countries together get at most 100 in peace and exactly 70 in conflict, so
\[
 105-70\delta \ \le\ \text{expected total payoff of the two countries}
 \ \le\ 100-30\delta.
\]
Thus $\delta\ge1/8$.

\emph{The conversation.} The risk of conflict offsets a weak country's gain from claiming strength. But why would the neighbor let two strong countries fight when both prefer 50 to 35? The key is to give the same equal split two labels, \emph{red} and \emph{blue}.

In round 1 each country privately reports to the neighbor. A weak country reports \emph{weak}. A strong country independently chooses red or blue with equal probability. In round 2 the neighbor broadcasts one of the five messages in Table~\ref{tab:peace}.

\begin{table}[!htb]
\centering
\caption{The neighbor's broadcast after the two private reports}\label{tab:peace}
\smallskip
\small\renewcommand{\arraystretch}{1.12}
\begin{tabular}{@{}p{0.27\linewidth}p{0.66\linewidth}@{}}
\toprule
Reports & Broadcast\\
\midrule
Both report weak & Propose a red or blue equal split with equal probability.\\
One color, one weak & Propose an equal split in that color with probability $3/8$. Otherwise offer 70 to the sender of the color and 30 to the other.\\
Same color & Propose an equal split in that color.\\
Different colors & Announce a breakdown.\\
\bottomrule
\end{tabular}
\end{table}

The five possible broadcasts are two colors of the equal split, two ways to divide the resource 70--30, and a breakdown. A weak country demands its proposed share. A strong country demands 70 if offered 70 and 50 if the proposed color matches its report. It withdraws otherwise. Both withdraw on breakdown.

Conflict occurs only when two strong countries send different colors, with probability $(1/2)^2(1/2)=1/8$. No broadcast can then secure peace. Each color matches just one report, and neither country will take 30. In all other cases the neighbor gets peace.

\emph{The countries' incentives.} Even after a false report the opponent demands its proposed share or withdraws on breakdown. Since each proposal divides all 100 units, the best demand consistent with peace is one's proposed share. We compare it with conflict.

A strong country sending either color gets a matching equal split with probability $1/2$ against a strong opponent and $3/8$ against a weak one. Given this proposal, the opponent is strong with probability $(1/2)/(1/2+3/8)=4/7$. Conflict therefore pays $(4/7)35+(3/7)70=50$ in expectation. An offer of 70 reveals a weak opponent and also matches the conflict payoff.

If a strong country reports \emph{weak}, an equal split in a given color is more likely against a weak opponent ($1/2$) than a strong one ($(1/2)(3/8)=3/16$), so conflict pays more than 50. The only other offer is 30 against a strong opponent, below 35. Withdrawing is optimal after either offer. Sending either color already earns the withdrawal payoff of 52.5.

\Needspace{6\baselineskip}
A weak country prefers every proposed share to conflict, since it is offered 30 only against a strong opponent. Reporting \emph{weak} gives 50 against a weak opponent and $(3/8)50+(5/8)30=37.5$ against a strong one. Sending either color gives $(3/8)50+(5/8)70=62.5$ against a weak opponent and $(1/2)50=25$ against a strong one. Either strategy yields $43.75$ in expectation. Since $V_2\le V_M$ by Section~\ref{sec:values}, both values equal $7/8$.
\end{proof}

Here the neighbor learns both types and can force conflict by announcing a breakdown. In four rounds, Corollary~\ref{cor:interests} gives the same outcome without letting the neighbor learn either type or change the probability of peace.

\section{Message precision and sequential rationality}\label{sec:scope}

\subsection{Why allow real-valued messages?}\label{sec:assumptions}

Finite message spaces suffice in the peace talks. For Theorem~\ref{thm:four}, even countably many messages per slot can be insufficient. In the example of \citet[Theorem~2]{adh2008}, a mediator enables three players to identify a secret with probability one. No cheap-talk equilibrium achieves this with a fixed deadline and countable message spaces. Under these restrictions there are only countably many possible histories of types and messages, even if players can send finite bit strings of arbitrary length. The proof combines two histories of positive probability that one player cannot distinguish.

With real-valued messages, every individual history can have probability zero. A single real number can encode infinitely many independent fair bits. Some false claims pass our checks only if a player guesses the entire sequence, an event of probability zero. \citet{laclauEtAl2024} also use atomless randomness to check messages.

\subsection{Why Bayesian Nash equilibrium?}\label{sec:bne}
\citet{forges1990} and \citet{gerardi2025} ask whether cheap talk can reproduce every communication equilibrium payoff. We use the same Bayesian Nash benchmark and ask how many rounds suffice to reproduce every communication equilibrium \emph{outcome}. Equal payoffs for the players need not imply equal value for the designer.

Sequential equilibrium, perfect Bayesian equilibrium, and even weak perfect Bayesian equilibrium require optimal play off path. Imposing this requirement on cheap talk would invalidate Theorem~\ref{thm:four}. In an example of \citet{gerardi2004} revisited by \citet[Example~1]{gerardiMyerson2007}, the sender and receiver each have two types. Both rule out the type pair with zero prior probability even off path, so one receiver type knows the sender's type.

In the receiver's preferred communication equilibrium, the mediator deters a lie by the sender. If the reports form that pair, the mediator recommends an action that hurts the sender. The informed receiver can obey this suboptimal recommendation in Bayesian Nash equilibrium because it never arises for that type under truthful reporting.

Sequential rationality requires the informed receiver to play the unique best response. If cheap talk reproduced the same outcome, one sender type could mimic the other. This would leave the informed receiver's action unchanged and induce the other receiver type to take an action the sender strictly prefers. The deviation works at any finite deadline, even with additional players who have no private information or final decision.

Full support would rule out this example and might allow us to require sequential rationality. It would also exclude types with a shared nonconstant component, as when two bidders in an auction observe the same confidential appraisal.

\section{Conclusion}\label{sec:conclusion}

Suppose the designer's only source of information is what players report. With at least three players, communication design can then reproduce every outcome of information design. With favorable equilibrium selection, four rounds suffice for three players and two rounds for four or more. The designer need not restrict audiences or message spaces.

A third player with no final decision can help two others reproduce a mediated outcome regardless of the third player's preferences or private information. In the database example, a rival benefits from an incorrect answer, yet the rival's presence makes certain success possible in four rounds. A second rival reduces the minimum to two. In either case, one fewer round brings the maximum probability of success down to zero.

In our peace talks example, even a neighbor that prefers conflict can help the countries attain the optimal probability of peace in four rounds without learning either country's strength. If the neighbor shares the designer's objective, two private reports and one public reply suffice to achieve the same probability of peace. The neighbor can thus take the place of a trusted mediator without committing in advance to a response rule.

\clearpage
\appendix
\section{Drawing recommendations from random bits}\label{app:sampling}

Both constructions use finite tables to deliver individual bits. How can such tables generate recommendations with arbitrary probabilities $q(\cdot\mid r)$ at each report profile $r$? We deliver a sequence of noisy observations of each recommended action. Each observation depends on finitely many input bits. Together the observations reveal the action almost surely, and all of them can be delivered in parallel.

The incentive argument places a further requirement on these observations. To simulate a deviator's information in~\eqref{eq:simulation}, we must be able to generate the deviator's observations from that player's recommendation alone, even conditional on the entire recommendation profile. Lemma~\ref{lem:sample} provides this property for both constructions.

\head{Conventions.}
Throughout the appendices, $d$ denotes the player who may deviate. We call a player who follows the prescribed strategy \emph{honest}. Bit arithmetic is modulo two. A uniform string consists of independent fair bits, with countably many positions unless a finite length is given. Fresh draws are independent across uses. Encode each player's types and actions by finite bit words of fixed positive length within each set. Each type and action has a designated word, and unused words decode to a fixed default.

An announcement addresses all other players. A private message addresses just one. Bundle all components for the same audience in the same round into one real, using a fixed Borel encoding with a default outside its image. Fill unused slots with constants and ignore them. Deviators may use raw messages as well as their decodings.

\head{Decoding.}
Fix a periodic schedule visiting all bit positions in all players' action words. At each visit generate one noisy observation of that bit for its owner. For each position, the owner takes the eventual majority of the observations received for that bit, with a default if the majority fails to stabilize. The schedule indexes the observations within the messages. It takes no additional rounds.

\begin{lemma}\label{lem:sample}
For any device $q$ and $n\ge3$, there are independent sampling strings $L_1,\ldots,L_n$ and a sequence of observations, each a function of finitely many report and sampling bits, with the following property. Fix any player $d$, any report profile $r$ and arbitrary values of $L_j$ for all $j\ne d$. If only $L_d$ is drawn from its prescribed law, the decoded action profile $a^*$ has distribution $q(\cdot\mid r)$. Conditional on any $a^*=a$ of positive probability, the observations for $d$ are independent noisy copies of the corresponding bits of $a_d$, each correct with probability $3/4$.
\end{lemma}
\begin{proof}
Each $L_j$ consists of a uniform string and independent auxiliary bits for observations of $j$. Add the uniform strings coordinatewise. Even after fixing all $L_j$ except $L_d$, the sum remains uniform and independent of the auxiliary bits. A probability is dyadic if it is an integer multiple of $2^{-l}$ for some nonnegative integer $l$. A partition into events of dyadic probability can be made using finitely many fair bits whenever the partition is finite. We use this fact one observation at a time.

\head{A preliminary experiment.}
Fix all auxiliary choices. In a preliminary experiment draw $a^*$ with probabilities $q_a=q(a\mid r)$. For a finite history $h$ of observations let $p_h(a)$ be the probability of that history given the draw $a$. Start with $p_\varnothing(a)=1$. We maintain $p_h(a)>0$ for all $a$ and require the unconditional mass $M_h=\sum_a q_a p_h(a)$ to be dyadic. The latter condition will let us generate each finite history using finitely many fair bits.

Suppose the next visit is to a bit of player $i$'s action. Let $f(a_i)$ equal $3/4$ if that bit is one and $1/4$ otherwise. The desired mass of the child ending in one is $D=\sum_a q_a p_h(a)f(a_i)$. Choose dyadic numbers strictly below and above $D$ in $(0,M_h)$, both within $\min_a p_h(a)/16$ of $D$. An auxiliary bit selects one of the two numbers. Denote the selected number by $D'$. Choose the bit's bias so that the mean of $D'$ under its prescribed distribution is $D$. This bit is part of $L_i$. Use a separate bit for each report profile, history, and sequence of earlier choices on the path. There are countably many. A player can generate each biased bit by comparing a fresh uniform draw with the prescribed bias. Only the realized bit enters the calculation.

Set
\[
 p_{h1}(a)=p_h(a)f(a_i)+D'-D,\qquad
 p_{h0}(a)=p_h(a)-p_{h1}(a).
\]
The two masses are $D'$ and $M_h-D'$. Both conditional probabilities are positive.

\head{Recovering the draw.}
For every $a$ and $h$, the adjustment to the probability of a correct observation conditional on $a,h$ has magnitude $|D'-D|/p_h(a)<1/16$. Thus the probability of a correct observation exceeds $11/16$, whatever the auxiliary choices. For a correctness indicator $B$, the conditional expectation of $2^{-B}$ is therefore at most $21/32$. Iterating over $l$ visits to any fixed position and applying Markov's inequality bounds the probability of at most $l/2$ correct observations by $(\sqrt{2}\,21/32)^l$. These bounds sum to a finite number. Thus every eventual majority is correct almost surely.

\head{Generating the observations.}
We can now dispense with the preliminary draw. Starting with the whole space of the summed uniform string, partition recursively. At a node of mass $M_h$, refine its finite collection of binary prefixes to a common depth large enough to allocate exactly $D'$ to child one. Take the first prefixes in lexicographic order with this total mass and give the remainder to child zero. This generates precisely the observation law of the preliminary experiment. At any fixed depth there are only finitely many histories, report profiles, and earlier binary choices. The union of the required input bits over these cases is finite. Decoding recovers the preliminary draw almost surely in the preliminary experiment, so the induced distribution of decoded actions is correct.

\head{What player $d$ learns.}
Finally average over the auxiliary bits in $L_d$. In the preliminary experiment the draw of $a^*$ is independent of all these choices. At a visit to $d$ the relevant auxiliary bit is fresh conditional on the earlier observations and choices. Averaging $D'-D$ gives zero. The next observation is therefore correct with conditional probability $3/4$ given $a^*$ and this past. Iteration gives the claimed product distribution. Since the preliminary draw equals the decoded action almost surely, this also proves the conditional claim for the implemented sequence.
\end{proof}

\section{Two rounds with four or more players}\label{app:short}

Fix $n\ge4$ and a device $q$. We extend the two-row table of Section~\ref{sec:extra} to each observation in Lemma~\ref{lem:sample}. Round 1 distributes the inputs in blocks, one missing block per player. In round 2 each sender supplies a table with one row for each possible value of the missing inputs. The other players know which row applies. They return labels that let the recipient read just that row.

\subsection{Sharing the inputs}\label{app:blocks}

In round~1, player $c$ splits their type word into $n-1$ shares as in \citet[Section~4]{ikp2010}. For each $j\ne c$, $c$ sends share $x_{cj}$ in a single message to the audience
\[
 W_{cj}=N\setminus\{c,j\}.
\]
The shares sum to the type word bit by bit modulo two. Player $c$ draws all but one independently and uniformly and sets the last to give the required sum. Any $n-2$ shares are therefore independent uniform words for every type of $c$.

For each $j$, let $c(j)$ denote the next player in cyclic order. Player $c(j)$ draws the sampling string $L_j$ of Lemma~\ref{lem:sample} independently and includes it in the message to $W_{c(j)j}$. Define block $j$ by
\[
 B_j=\bigl((x_{cj})_{c\ne j},L_j\bigr).
\]
The first messages also contain the labels defined in Section~\ref{app:tables}. These are separate from the blocks.

Define the blocks from the messages actually sent, applying the same decoding rules to a deviating sender. Every honest player other than $j$ knows the same $B_j$. For each component, every such player either sent or received the corresponding message. In particular, a deviating sender cannot supply different values of one component to different members of the audience. Summing each sender's shares and decoding gives a report profile $r$. Every honest player reports their true type.

\subsection{Delivering a single observation}\label{app:tables}

Fix an observation for player $i$. By Lemma~\ref{lem:sample}, we can write it as $F(b_1,\ldots,b_n)\in\{0,1\}$, where $b_j$ lists a fixed finite set of bits of $B_j$. The list can be empty. Run the following procedure in parallel for all observations and recipients, with independent labels for each table.

Each sender $s\ne i$ supplies one table to $i$. The rows range over the possible words $w$ in place of $b_s$. Player $s$ knows every argument except $b_s$ and can therefore fill the table. Player $i$ knows $b_s$, as does each member of $W_{si}$.

\head{Round 1.}
Before seeing any inputs from others, player $s$ draws a separate uniform string $K_w$ for each row and includes the list of strings in the message to $W_{si}$. Player $i$ receives none of them in this round.

\head{Round 2.}
Player $s$ privately sends $i$ the table
\[
 D_s(w)=
 \begin{cases}
 K_w & \text{if } F(b_1,\ldots,b_{s-1},w,b_{s+1},\ldots,b_n)=1,\\
 U_w & \text{otherwise},
 \end{cases}
\]
where each $U_w$ is a fresh uniform string. At the same time, each player in $W_{si}$ privately sends $i$ the single label $K_{b_s}$ from the list received from $s$.

\head{Reading the tables.}
The table from $s$ votes for one if $D_s(b_s)$ matches at least one label returned for that table by a member of $W_{si}$. Otherwise it votes for zero. Player $i$ takes the majority of the $n-1$ votes, breaking ties in favor of zero. Player $i$ then decodes the action from the resulting observations as in Lemma~\ref{lem:sample}.

\subsection{Correctness and incentives}\label{app:short-law}

\head{What honest players learn.}
Suppose at most one player deviates. Fix an honest recipient $i$ and an honest table sender $s$. At least $n-3\ge1$ members of $W_{si}$ are honest. Each returns $K_{b_s}$, so there is a match if the observation is one. If it is zero, the entry is $U_{b_s}$. Conditional on the first round and the deviator's seed, this fresh string is atomless and independent of all the returned labels. Simultaneous delivery is essential here. The probability of a false match is zero, even across the countably many tables.

Thus at least $n-2$ of the $n-1$ tables vote for the correct observation, a strict majority. All honest players recover the observations for the same blocks almost surely. Write $a^*$ for the full profile obtained by decoding the observations for those blocks. Without deviations the reports are truthful and the sampling strings have their prescribed laws, so $a^*$ has distribution $q(\cdot\mid t)$.

\head{What a deviator learns.}
Fix a deviation by $d$. To verify \eqref{eq:simulation}, first draw the deviator's seed and compute $d$'s first messages. These determine the report $r_d$. Simulate $d$'s round-1 inbox as follows. For each honest sender, draw the $n-2$ shares visible to $d$ independently and uniformly. Draw the visible sampling strings and the lists of labels addressed to groups containing $d$ from their prescribed laws. This gives the correct joint distribution for every $t_{-d}$. In particular, all blocks except $B_d$ are now known to $d$. We can also compute $d$'s outgoing round-2 messages.

\head{Drawing the recommendations.}
For fixed other types, the missing shares of honest senders are determined by their type words and the visible shares. The string $L_d$ is still an independent draw by $c(d)$, who is honest. Lemma~\ref{lem:sample} therefore gives
\[
 a^*\sim q(\cdot\mid r_d,t_{-d})
\]
conditional on the simulated history so far. The other players actually take actions $a^*_{-d}$. Given $a^*$, the observations for $d$ can be drawn from $a_d^*$ alone by independently copying each requested bit correctly with probability $3/4$.

\head{Simulating the replies.}
It remains to reproduce the replies to $d$ from these observations. For each table the sender and every member of the sender's group are honest. Conditional on the blocks and the deviator's first-round information, all entries of the table are independent uniform strings. Each entry uses one of two independent draws with the same law, since the labels for these tables were sent only to groups excluding $d$. The only dependence between the table and the returned labels is in row $b_s$, which $d$ knows how to locate.

Thus we can draw all table entries independently. If the simulated observation is one, return the entry in row $b_s$ as the label from every member of $W_{sd}$. If it is zero, draw one more independent uniform string and return that same string for every member. Use the same observation for all tables that deliver it. This reproduces the entire inbox without using any other recommendation. All independent draws for this simulation can be included in $\xi$ in \eqref{eq:simulation}. The operations use countably many coordinates and are Borel measurable. Section~\ref{sec:incentives} now gives the claimed equilibrium. \hfill$\square$

\section{Four rounds with three players}\label{app:proof}

Fix $n=3$ and a device $q$. With only two senders per recipient, we check the plans from which replies are computed.

Section~\ref{app:calculation} derives replies for fixed inputs and randomness, as in \citet[Section~10.1]{akp2023}. Infinite precision lets us run countably many checks in parallel, so an inconsistent plan passes with probability zero (Sections~\ref{app:record}--\ref{app:opening}). Section~\ref{app:rounds} describes the four rounds and the continuations in Table~\ref{tab:rounds}. Section~\ref{app:law} verifies~\eqref{eq:simulation}.

\subsection{A calculation with fixed inputs}\label{app:calculation}

Two moves specify functions to be evaluated within the four rounds. First, player $i$ sends a private bit string $m_{ij}$ to each $j\ne i$. Then $i$ makes a public reply $b_i$. A player's \emph{calculation seed} lists the realized bits of the random choices for these moves, drawn using the player's private seed. A biased draw contributes just its realized bit even when generating it requires a real number. Each $m_{ij}$ depends on the sender's report word and calculation seed. The reply also uses the messages received.

Each message bit depends on finitely many input bits, so a finite table can specify each reply bit in advance. Decoding the final action may use the entire sequence.

\head{Delivering one player's observations.}
Assign $L_i$ to the cyclic successor of $i$ as part of that player's calculation seed. Thus even after fixing the seed of player $d$, the string $L_d$ is supplied by someone else. Conditional on all other sampling strings, Lemma~\ref{lem:sample} applies.

Fix a recipient $i$ and let $j,\ell$ be the other players. Each player splits their report word and sampling inputs into two strings that sum to the original, choosing the first uniformly. Player $i$ sends one piece to $j$ and the other to $\ell$. Players $j$ and $\ell$ each keep one piece of their own split and exchange the remaining pieces. Use independent splits across recipients and the same split for all observations of a given recipient.

By Lemma~\ref{lem:sample}, each observation for $i$ is a bit $F(x,y)$, where $x,y$ list finitely many pieces held by $j,\ell$, respectively. The senders use shared randomness to convey this bit in simultaneous replies \citep{feigeEtAl1994}. In the first move, $j$ also sends $\ell$ a uniform shift $s$ of the same length as $y$ and independent fair bits $h_z$, one for each possible value $z$ of $y$. Player $i$ sends each sender an independent uniform \emph{pad} of the same length as that sender's reply. Use fresh draws for each observation.

In the reply move, before adding their respective pads, the two senders produce
\[
 \begin{array}{ll}
 j: &\text{the table }(\Gamma_z)_z\text{ defined by }\Gamma_{z+s}=F(x,z)+h_z,\\
 \ell: &\text{the address and bit }(y+s,h_y).
 \end{array}
\]
They add the pads to their replies and broadcast. Player $i$ removes the pads and reads $\Gamma_{y+s}+h_y=F(x,y)$. Collect all first-move sends and all public replies in the strings $m_{ij}$ and $b_i$ defined above.

\begin{lemma}\label{lem:calculation}
Fix the raw report word and calculation seed of a player $d$ arbitrarily. Each player follows the calculation using their own inputs. For every profile of other report words, the decoded actions have distribution $q(\cdot\mid r)$. The incoming first messages $I_d=(m_{id})_{i\ne d}$ have a law independent of the other reports. Conditional on the decoded action profile, the joint law of $I_d$ and all replies $b=(b_i)_{i\in N}$ can be generated from $d$'s fixed inputs and $a_d^*$ alone, by the same procedure for every profile of the other reports.
\end{lemma}

\begin{proof}
The algebra for reading an observation works for any fixed choices by one player. Lemma~\ref{lem:sample} therefore gives the action distribution. Player $d$ receives at most one piece of each other player's split. Those pieces are jointly uniform conditional on the reports and sampling inputs. All the other first messages to $d$ are separate random choices. Hence $I_d$ is independent of the noisy observations and decoded actions at fixed reports.

Draw $I_d$ from this law and compute $b_d$ from it and the fixed inputs. For every reply component whose sender and recipient both differ from $d$, the pad is independent, used once, and absent from $I_d$. Generate these parts as independent uniform strings.

To simulate the replies to $d$, use Lemma~\ref{lem:sample} to generate $d$'s noisy observations. Given the input pieces, the shifted address, the selected bit $h_y$, and all entries away from the shifted address are independent uniforms. This follows by first drawing the shift and then using separate table masks. The selected entry is the observation plus $h_y$. These distributions depend on the pieces only through the observation. Both senders are distinct from $d$ and use fresh randomness at every visit. Add the pads in $d$'s fixed seed. The resulting simulation works jointly for all observations despite reuse of pieces, since it works on every finite list of coordinates.
\end{proof}

\subsection{Recording and checking a plan}\label{app:record}

\head{The plan.}
Before receiving any message, each player records the replies implied by one report and one calculation seed.
For each ordered pair $i,j$ with $i\ne j$, receiver $j$ prepares a new uniform pad $\rho_{ij}$ for $m_{ij}$. These pads are independent of all calculation seeds. The value to be made public is
\begin{equation}
 M_{ij}=m_{ij}+\rho_{ij}.
 \label{eq:masked}
\end{equation}
In $m_{ij},\rho_{ij}$, and $M_{ij}$, the first index is the sender of $m_{ij}$ and the second is its recipient. Thus the recipient owns $\rho_{ij}$. Player $i$'s plan records the following bits.
\begin{enumerate}[beginpenalty=10000]
\item The report word, calculation seed, and pads $\rho_{ji}$ for all $j\ne i$.
\item Each outgoing bit of $m_{ij}$, computed from the report word and calculation seed.
\item For every bit of $b_i$, a table giving the reply for all possible values of the finitely many incoming bits of $M_{ji}$ needed to produce it. In constructing an entry, player $i$ adds the pads $\rho_{ji}$ to recover the corresponding inputs and applies the calculation's reply formula.
\end{enumerate}
The indices needed for any reply bit can be fixed before communication by taking a finite union over the possible inputs to its finite table. Give every outgoing bit and every table entry a distinct position even if two functions agree.

Every finite Boolean function can be expressed using products, sums modulo two, and constants. For example, an indicator of a particular input word is a product of factors equal to the input bit or one plus that bit. Introduce intermediate bits for each finite computation. A valid plan is then described by countably many equations
\begin{equation}
 xy=z,\qquad x,y,z\text{ affine functions of finitely many plan bits}.
 \label{eq:gate}
\end{equation}
An affine equality can use multiplication by one. The computations are acyclic, so passing all equations forces every outgoing bit and table entry to agree with a single choice of the input bits. No equation tests how likely a particular seed is.

\head{The record and its shares.}
For every equation prepare countably many independent repetitions of the following check. Each repetition appends five new bits to the plan. An honest player draws independent fair bits $\beta_1,\beta_2$ and enters
\[
 \beta_1,\quad\beta_2,\quad c_{00}=\beta_1\beta_2,\quad c_{10}=\beta_2 x,\quad c_{01}=\beta_1 y.
\]
The first three bits form a multiplication triple \citep{beaver1991}. None of the five enters the plan's affine functions. We call the enlarged vector the player's \emph{record}.

In round 1 player $i$, the \emph{issuer}, privately sends each other player $h$, a \emph{holder}, a share of $i$'s record. One holder receives a uniform bit vector and the other the record plus that vector. Each share alone is uniform independently of the record. The issuer keeps both copies.

For the proof, the \emph{reference record} of any issuer is the sum of the shares actually sent in round 1, interpreted with the agreed decoder. Write $[z]_h$ for holder $h$'s share of a coordinate or block $z$ of an indicated issuer. A \emph{row} is a linear function of a finite set of coordinates. To \emph{open} a row on a share means to determine its value publicly. Adding the values across holders gives the row on the record. For an affine function add the constant only once.

\head{Checking the equations.}
In round 2 each player independently announces a fresh uniform pair of bits for every issuer, equation, and repetition. Sum the three pairs for each check to obtain the challenge $(\lambda,\mu)$. In round 3 open the linear parts of the following expressions on each share and combine them as above.
\begin{equation}
 U=\beta_1+\lambda x,\qquad V=\beta_2+\mu y,\qquad
 W=c_{00}+\lambda c_{10}+\mu c_{01}+\lambda\mu z.
 \label{eq:check}
\end{equation}
The record passes if $UV=W$ in every check \citep[for a related product test, see][Section~7.1.2]{akp2023}. For an honest issuer, $U,V$ are independent uniform bits conditional on the plan and the challenges, and $W=UV$.

For any fixed record violating $xy=z$, sum the four residuals $UV+W$ over the four possible challenge pairs. Every term cancels except $xy+z=1$. Thus at least one pair detects the violation for every choice of the five additional bits. Given the round-1 data, the challenges are independent uniform pairs by simultaneity and the fresh contribution of an honest player. The probability that the first $l$ repetitions on the reference record all miss the violation is at most $(3/4)^l$. Apply this bound before selecting any continuation and take a countable union over equations. Consequently a false plan cannot pass with positive probability when its reference rows are opened correctly.

\subsection{How to open a row}\label{app:opening}

We use information checking \citep{rabinBenor1989} to resolve conflicting claims about a row without requiring disclosure of the entire share. By the end of round 2, the players know whether there is a dispute and, if so, which player will act as mediator.

In this subsection fix an issuer $i$, a holder $h$, and a \emph{verifier} $\ell$ chosen in advance outside this pair. Write $x=(x_j)_j$ for the share sent from $i$ to $h$, indexed by positions $j$. Use two independent copies of the following data, one for round-3 openings and one for round-4 openings. The issuer sends $x$ only once. Both copies use this same decoded share. Use fresh data for distinct ordered pairs. Within one copy the same data cover all requested rows. Sums and products of a bit with a string are componentwise.

\head{Round 1.}
The issuer draws a uniform string $\alpha$, called the key, and, for each position $j$, a uniform string $y_j$. For each $j$ and positive integer $l$, the issuer also draws a fair bit $f_{jl}$ and a uniform string $g_{jl}$. All these draws are independent. The issuer sends $y,f,g$ to the holder, along with the share, and the following data to the verifier.
\[
 \alpha,\qquad c_j=y_j+x_j\alpha,\qquad
 e_{jl}=g_{jl}+f_{jl}\alpha .
\]
Simultaneously the holder privately sends the issuer independent fair bits $w_{jl}$. The issuer must send the round-1 data before seeing these bits.

\head{Round 2.}
The issuer and holder each announce their own copy of the same array
\begin{equation}
 (w_{jl},u_{jl},v_{jl}),\qquad
 u_{jl}=f_{jl}+w_{jl}x_j,\quad
 v_{jl}=g_{jl}+w_{jl}y_j .
 \label{eq:array}
\end{equation}
If their accounts differ, the pair is in dispute. Section~\ref{app:rounds} specifies how the players proceed in a dispute. Otherwise the common array is used below. No third party can cause two honest parties to disagree.

\head{Opening in round 3 or 4.}
The requested rows are determined by earlier public announcements. For each row $L$, issuer and holder simultaneously announce their claims for $Lx$. The holder also announces the string $Ly$, where the same linear combination is applied to the strings $y_j$. The verifier simultaneously reveals $\alpha,c,e$ for this copy. Equal claims stand. For unequal claims, check whether
\begin{equation}
 v_{jl}+u_{jl}\alpha=e_{jl}+w_{jl}c_j
 \quad\text{for every }j,l .
 \label{eq:verify}
\end{equation}
If any check fails, use the holder's claim. If all pass, use the holder's claimed bit $z$ with accompanying string $b'$ if $b'+z\alpha=Lc$, and otherwise use the issuer's claim.

\begin{lemma}\label{lem:opening}
Against a unilateral deviation, on the event of no round-2 dispute, every requested row in both opening rounds gives its reference value almost surely.
\end{lemma}
\begin{proof}
Two honest parties agree regardless of the verifier. Fix a deviating issuer's round-1 messages before the holder's bits arrive. If $c_j\ne y_j+x_j\alpha$, a pass of \eqref{eq:verify} for the honest holder's array requires
\[
 w_{jl}(c_j+y_j+x_j\alpha)=g_{jl}+f_{jl}\alpha+e_{jl}.
\]
At most one bit solves each equation. The probability of passing the first $l$ tests at that position is at most $2^{-l}$. This bound applies to the intersection of passing and avoiding a dispute, since agreement forces the honest holder's array. Almost surely, either a test fails or every $c_j$ is correct. In the latter case the honest holder's string verifies. The holder's claim is used in either case.

If the holder deviates, agreement forces the honest issuer's array, so \eqref{eq:verify} passes. The holder may have chosen the bits $w_{jl}$ arbitrarily. The holder's information before opening excludes the key $\alpha$ of this copy. Indeed, the issuer's round-2 account uses only data the holder already knows. The verifier has not used this key publicly, and the other copy is independent. These facts hold also when the round-4 requests depend on the round-3 openings. For a false bit $z\ne Lx$, acceptance requires $b'+Ly=\alpha$. Conditional on the holder's information, a particular guess of the independent uniform string has probability zero. A countable union covers all possible rows and both copies.
\end{proof}

\subsection{The four rounds and all continuations}\label{app:rounds}

We now combine the rules in Sections~\ref{app:record} and~\ref{app:opening}. Fix an ordering of players and pairs in advance. The strategies do not designate any player as the deviator.

\head{Round 1.}
Distribute record shares and the data for both opening rounds as above.

\head{Round 2.}
Send the arrays in \eqref{eq:array} and the challenges for \eqref{eq:check}. For each $i\ne j$, the players will need to reconstruct the masked message $M_{ij}$ in round 3 without revealing $m_{ij}$ to the third player. To do this, $i$ and $j$ separately announce the same sum
\begin{equation}
 S_{ij}=[m_{ij}]_j+[\rho_{ij}]_i.
 \label{eq:cross}
\end{equation}
The first term is a share of $i$'s record and the second of $j$'s. Each endpoint knows both, one as issuer and one as holder. Disagreement here also puts the pair in dispute. If the announcements agree, the sum is correct under any unilateral deviation since at least one endpoint is honest.

\head{If there is a dispute.}
Use the first disputing pair. Let $k$ be the player outside that pair. In round 3, $k$ privately collects the other two players' type reports and adds $k$'s own type. In round 4, $k$ draws a fresh action profile from $q$ given the resulting reports and privately recommends the corresponding action to each of the other two. All three take the actions drawn for them. This completes the conversation. Under a unilateral deviation this outside player must be honest.

\head{Round 3 without a dispute.}
Open the rows in \eqref{eq:check}. For each link $i,j$, also open separately each share of $m_{ij}$ and $\rho_{ij}$ held by a player outside $\{i,j\}$. Their sum together with $S_{ij}$ gives $M_{ij}$ in \eqref{eq:masked}. Crucially, the two terms in \eqref{eq:cross} are never opened separately.

\head{Round 4 after a failed check.}
If a record fails \eqref{eq:check}, exclude its issuer. Under a unilateral deviation only the deviator can be excluded by Lemma~\ref{lem:opening}. The two remaining players privately exchange types. At the same time the first of them sends the other a table, keeping a copy. For each possible pair of types it contains an independent draw from $q$ at those types and a fixed default report for the excluded player. Both players take their own actions from the row for their exchanged types. The excluded player receives no table or report and is prescribed a default action. The table is finite and can be prepared before the supplier knows which row applies.

\head{Round 4 when all checks pass.}
Open the share of each holder for exactly one entry of each reply table, indexed by the relevant public bits of $M_{ji}$ for sender $i$. Sum the opened shares to obtain the reply bits. Players use their own calculation seeds to read their noisy observations from the replies, decode their recommendations, and take the recommended actions.

Complete all unspecified cases, including multiple failed records, by fixed defaults. When everyone follows the strategy, there is no dispute and all checks pass. The recovered replies coincide with the prescribed calculation. Hence by Lemma~\ref{lem:calculation} the outcome conditional on any $t$ is $q(\cdot\mid t)$. With one deviation, if all checks pass without a dispute, the reference records still encode valid plans almost surely. In particular, all honest actions are those of the calculation with the report word and calculation seed recorded by the deviator. It remains to establish what the deviator learns.

\subsection{The information available to a deviator}\label{app:law}

Fix $d$'s deviation, type, and private seed. To verify~\eqref{eq:simulation}, first determine the continuation and the effective report of $d$ without using $t_{-d}$. We can then draw the recommendations and complete $d$'s history using only the recommendation $a_d^*$ and the preliminary draws.

Let $\omega$ denote the honest players' calculation seeds. They include the sampling inputs, splits, shifts, masks, and reply pads in Section~\ref{app:calculation}. They exclude the new pads $\rho_{ij}$, record shares, and checking data. We draw preliminary variables $\xi_0$ independently of $\omega$, with a law that is the same for all $t_{-d}$. They include hidden draws used to generate honest messages. At every step, a deviating move is evaluated only on the history visible at that step.

\Needspace{6\baselineskip}
\subsubsection{Simulating the checking data}

Suppose both issuer and holder are honest. Fix their share $x$. For each opening copy we can draw $\alpha,c,e,w,u$ independently uniformly in their respective spaces and set
\begin{equation}
 v_{jl}=e_{jl}+w_{jl}c_j+u_{jl}\alpha .
 \label{eq:change}
\end{equation}
Indeed, for fixed $x,\alpha,w$, the original remaining inputs are recovered by
\[
 y_j=c_j+x_j\alpha,\qquad
 f_{jl}=u_{jl}+w_{jl}x_j,\qquad
 g_{jl}=e_{jl}+f_{jl}\alpha.
\]
These are translations of independent uniform draws. They give precisely \eqref{eq:array} and handle all uses of a common $y_j$ and $\alpha$. Thus even a deviating verifier's information before an opening can be generated without $x$. At the opening the only new input needed is $Lx$, since $Ly=Lc+(Lx)\alpha$. Use the same draws across rows and the actual data supplied to the verifier, even if the verifier later announces something different.

For an honest issuer with holder $d$, first generate the share sent to $d$. From this share we can generate the checking data for that pair and compute the issuer's array in~\eqref{eq:array} for any bits $w_{jl}$ sent by $d$. When $d$ is the issuer, $d$'s round-1 messages fix the shares and checking data the honest players receive. The honest holder sends independent fair bits $w_{jl}$. None of these operations requires any other part of an honest record.

\head{The second share.}
There are just two holders of each honest record. Given the share sent to $d$, any linear row on the other share is the row total minus its value on $d$'s share. Thus we need only simulate the totals of rows that are opened, using the same known share throughout. For an affine expression first remove its constant.

\subsubsection{Generating the history in order}

\head{Through round 2.}
Fix $d$'s round-1 sends. Draw $d$'s share of each honest record independently and uniformly. Generate the checking data as above. This gives $d$'s round-1 information, including the bits $w_{jl}$ received as issuer. In particular the joint distribution of all incoming round-1 messages is independent of the other types. Compute $d$'s round-2 sends from the information actually available to $d$. Draw the honest players' contributions and form the public challenges $(\lambda,\mu)$. The two accounts of each checking array are now available.

For each ordered pair of honest players $i,j$, draw $M_{ij}$ independently uniformly. Conditional on the calculation seeds this is equivalent to setting $\rho_{ij}=M_{ij}+m_{ij}$, since the original pad was fresh uniform. The only holder outside $\{i,j\}$ is $d$. Hence both honest announcements of \eqref{eq:cross} equal
\[
 S_{ij}=M_{ij}+[m_{ij}]_d+[\rho_{ij}]_d .
\]
The two contributions inside $S_{ij}$ are never needed separately.

On a link incident to $d$, the honest announcement uses just one share sent to $d$ and one sent by $d$. It is already known. We can now determine whether there is a dispute and, if so, which pair is selected. In particular all this information has been generated without the other types or the honest calculation seeds.

\head{Through round 3.}
Compute the deviator's third sends from this history. In a dispute the effective report is the type that $d$ sends to the selected outside player. The other reports go privately to that player. In round 3, $d$ receives only the constants sent in unused slots.

Otherwise, for each honest check in \eqref{eq:check}, take $U,V$ as fresh independent uniform bits and set $W=UV$. This is the correct distribution conditional on the plan and the challenges. Subtract each affine constant and the corresponding row of $d$'s known share to obtain the other holder's row. The honest players check $d$'s record using the shares and checking data $d$ sent in round 1. By Lemma~\ref{lem:opening}, the decision whether that record fails is almost surely the result of applying the public tests to $d$'s reference record, regardless of $d$'s round-3 claims. Hence the choice of continuation depends only on the preliminary draws. The effective report is the default on failure and otherwise the decoding of the recorded word. When the plan is valid, its raw word and calculation seed are also fixed by these draws.

For a link from $d$ to an honest player the receiver's pad has a fresh uniform total. Subtract $d$'s share as above. In the reverse direction the honest sender's total $m_{id}$ is part of the calculation inbox $I_d$. Defer that subtraction until $I_d$ is supplied. The accompanying strings follow from \eqref{eq:change} or, for pairs involving $d$, from their round-1 messages.

This specifies $\xi_0$. To verify the independence claim, condition first on the other types and on $\omega$. The changes of variables for fresh pads, checking data, and the two shares preserve their conditional laws. The only deferred inputs for round 3 are the indicated components of $I_d$. Every preliminary draw uses the same distribution for every conditioning value. Thus $\omega$ retains its original product distribution conditional on $\xi_0$. More explicitly, with $H_d^3$ denoting $d$'s history through round 3, we have generated, almost surely,
\[
 \begin{split}
 (\text{continuation},\text{effective report},\text{recorded inputs})
    &=\mathsf{Select}(\xi_0),\\
 H_d^3&=\gamma\bigl(\xi_0,I_d(t_{-d},\omega)\bigr)
 \end{split}
\]
for measurable functions $\mathsf{Select},\gamma$. Use dummy recorded inputs when they are unnecessary. In a dispute $\gamma$ ignores the inbox $I_d$. This representation does not assert independence of $\omega$ from the observed history.

\subsubsection{Completing the simulation}

Conditional on $\xi_0$, let $r_d$ be the effective report just specified. Draw $a^*$ from $q(\cdot\mid r_d,t_{-d})$. There are three cases.

\head{A dispute.}
The outside player makes exactly this fresh draw. Evaluate $d$'s last sends using $H_d^3$. Give $d$ the recommendation $a_d^*$ and the prescribed constants in unused slots. The honest players take $a^*_{-d}$.

\head{A failed check.}
The incoming first messages $I_d$ can be drawn from their type-independent marginal in Lemma~\ref{lem:calculation}. Honest first messages of the calculation use no input of $d$, so this is valid even when $d$'s record is invalid. Complete the third-round history and compute $d$'s last sends. All private deliveries in round 4 take place among the remaining players. The table they use is fresh, so their selected actions have the joint law of $a^*_{-d}$ independently of that history at the fixed types. The simulation of $d$'s view ignores $a_d^*$.

\head{All checks pass.}
The recorded inputs of $d$ are fixed, and the other calculation seeds have their prescribed distribution. By Lemma~\ref{lem:calculation} we can draw $(I_d,b)$ jointly from $a_d^*$ and the recorded inputs alone. Use this same $I_d$ to complete $H_d^3$ and evaluate $d$'s last sends from $H_d^3$, without revealing $b$ to $d$.

The public $M_{ij}$ determine the selected entries. For each selected honest entry the corresponding bit of $b$ is its total. Subtract $d$'s known share to obtain the other holder's bit and generate the accompanying strings as before. To open entries in $d$'s record, the honest players use the shares and checking data $d$ sent in round 1. The resulting replies give the honest players exactly $a^*_{-d}$.

In all three cases the conditional simulation of the entire view uses only $\xi_0$, $a_d^*$ and fresh randomness. Its law jointly with the others' actions is correct, because the draws in the calculation case were conditional on the \emph{whole} profile $a^*$ and used only $a_d^*$. Put the independent seed for that simulation, together with the deviator's original seed and $\xi_0$, into $\xi$ in \eqref{eq:simulation}. The effective report ignores the simulation seed. This proves the required representation for every fixed $t_{-d}$.

All arrays have countably many coordinates. The finite operations, countable tests and decoding rules are Borel. For instance, eventual agreement with a given bit is a countable union of countable intersections of finite-history events. Use measurable versions of conditional distributions with fixed defaults on null histories. We may thus integrate over the deviator's seed. No step requires a common probability-one event across different deviations. This proves the four-round upper bound for three players. \hfill$\square$

\clearpage
\pdfbookmark[1]{References}{references}

\end{document}